# AI-Generated Academic Texts: Authorship, Autonomy, and Emerging Epistemic Challenges

**Marcelo de Araujo**[a]

**Abstract**

The increasing automation of academic writing raises ethical and epistemic questions that extend beyond conventional concerns about plagiarism and authorship. Revisiting the concept of meta-authorship introduced in 2016, this chapter examines its relationship to the more recent Senior Author Analogy and argues that the emergence of prompt engineering invites us to reconsider the nature of epistemic participation in the production of academic texts. Even if researchers can legitimately claim authorship of AI-generated papers, questions remain concerning the intellectual capacities traditionally cultivated through writing. Drawing on philosophical reflections on the relationship between writing and thinking, the chapter explores the possible implications of AI-mediated textual production for the acquisition and intergenerational transmission of epistemic competences. It also examines two emerging challenges – data leakage and large language model (LLM) collapse – that may affect the attribution of intellectual contributions and the preservation of epistemic diversity. The chapter argues for a broader understanding of the ethics of AI-generated academic texts, extending beyond authorship to the conditions under which knowledge and understanding are produced.

## 1. Introduction

The ethics of using AI systems to generate academic texts has been discussed for at least ten years. In an article published in 2016, I introduced the concept of “meta-authorship” in order to examine the role researchers might play in the production of AI-generated academic texts (Araujo, 2016b). At the time, conversational AI systems such as ChatGPT and Claude were not yet available, nor was there a widespread generative AI ecosystem. Discussions concerning artificial intelligence and writing focussed instead on issues such as plagiarism detection software, automated paraphrasing, and rudimentary text-generation systems. Rather than asking whether AI-generated texts should simply count as cases of plagiarism, the paper explored the possibility that authorship might – in what then still seemed a distant future – become partially dissociated from direct textual production. In retrospect, some of the issues raised there foreshadow aspects of more recent debates concerning authorship, responsibility, and human oversight in AI-assisted research and writing. However, my objective here is not simply to restate the thesis of the 2016 paper, but to revisit and partially revise it in light of new technological conditions and recent discussions concerning the impact of AI systems on academic authorship.

[a] Federal University of Rio de Janeiro, Faculty of Law; State University of Rio de Janeiro, Department of Philosophy. http://orcid.org/0000-0001-8934-6195. ✉ marceloaraujo@direito.ufrj.br.

In the 2016 paper, the question of whether an AI system could count as the “author” of an AI-generated paper is left open for debate. The question that then interested me was rather whether a human researcher could be considered the “author” of an AI-generated paper. I argued that just as doctoral dissertations result from the collaboration between a doctoral student, on the one hand, and a doctoral supervisor, on the other, a research article could result from the collaboration between an AI system and a human researcher. A doctoral supervisor is surely not the author of the doctoral dissertation he or she supervises. But from this it does not follow that he or she does not significantly contribute to the final product: the dissertation submitted by the doctoral student. I argued that researchers, in a similar way, should not be considered authors, but “meta-authors” of AI-generated texts: they prompt and steer an AI system to generate a text within certain thematic and methodological constraints, suggesting corrections, improvements, or further revisions as they see fit. I also argued – on rather speculative grounds – that as long as researchers are transparent about the use of AI tools, and the AI system does not plagiarise from others, meta-authorship might become a legitimate practice in the academic setting.

More recently, Clint Hurshman and colleagues have addressed this question with the “Senior Author Analogy”. A researcher may interact with an AI system in the same way a senior author interacts with one or more postdoctoral researchers in the context of a joint research project. The senior author provides instructions for the generation of a first draft and then suggests corrections and revisions for further improvement. Although the senior author may not have written a single sentence of the final version of a paper produced in collaboration with the entire research team, he or she is entitled to be listed as one of the authors. In like manner, a researcher may not have written a single sentence of an AI-generated text, having provided, instead, a sequence of several prompts with instructions concerning thematic scope, methods, data, corrections, further revisions, and final adjustments, until he or she approves the final version as fit for publication. However, as long as the use of AI tools is disclosed, and standard criteria for authorship are met, he or she may be credited with authorship of the paper (Hurshman *et al.*, 2025).

Neither the concept of meta-authorship nor the Senior Author Analogy establishes that an AI system could be listed as one of the authors of an AI-generated paper – but neither precludes that possibility. What matters is rather whether the researchers involved in the creation of an AI-generated paper meet ethically acceptable standards of academic integrity. Both the meta-authorship approach and the Senior Author Analogy suggest that one can meet these standards without actually having generated the text oneself – without direct involvement in textual production to be submitted for publication. However, while the meta-authorship approach denies the researchers the status of authors of an AI-generated text, the Senior Author Analogy attributes authorship to them. It is at this point that the meta-authorship approach and the Senior Author Analogy begin to diverge (Fig. 1).

| | **Meta-Authorship Approach**<br>Araujo (2016b) | **Senior Author Analogy**<br>Hurshman et al. (2025) |
| --- | --- | --- |
| **Human agent analogous to** | Doctoral supervisor | Senior author |
| **AI system analogous to** | Doctoral student | Postdoctoral researcher |
| **Human epistemic status** | Meta-author | Author |
| **Main implication** | Intellectual contribution need not entail authorship. | Authorship need not entail writing. |

**Fig. 1**. The Meta-Authorship Approach and the Senior Author Analogy.

A senior author is the co-author alongside the other (human) members of a research team. But if the “research team” consists of an AI system, and if the AI system itself cannot be listed as co-author, due to the constraints imposed by current criteria for authorship, then we seem forced to conclude that the researcher – let us suppose there is only one researcher involved in the publication – should be credited with the entire authorship of the paper. Yet that cannot possibly be the case. The AI system, admittedly, performed functions analogous to those of co-authors. We would therefore either have to accept that the system itself should be granted authorship or deny that the human researcher is the sole author of the paper. The approach I proposed in the 2016 paper circumvented this problem by denying authorship to the human researcher collaborating with a sophisticated AI system. The researcher acts, as I suggested there, not as a senior author but as a supervisor. A supervisor is not the author of a doctoral dissertation, but neither is he or she denied recognition for the kind of expertise and epistemic guidance without which a doctoral dissertation could not exist in the first place. Even Ludwig Wittgenstein, who submitted the already published *Tractatus Logico-Philosophicus* as his doctoral dissertation, had Frank Ramsey as his doctoral supervisor (Monk, 1991, p. 259). Yet Ramsey was not a co-author of the work, whatever his contributions to Wittgenstein’s thinking may have been. The human counterpart to a supervisor, in the case of an AI-generated research paper, is therefore neither an author nor a co-author in the ordinary sense, but rather what I called a meta-author in the 2016 paper. Meta-authorship is thus a category in its own right and should not be conflated with authorship proper. Not everyone and everything that contributes to the “intellectual ecology” in which research papers and doctoral dissertations are produced thereby qualifies for authorship. As Phil Hutchinson recently observed, “AI might increasingly become part of that intellectual ecology” (Hutchinson, 2026, p. 286).

The concept of meta-authorship was discussed in the 2016 paper on purely theoretical grounds, since the technology available at the time had not yet made urgent the question concerning the nature of AI-generated academic texts. The current situation is markedly different. AI systems have become increasingly sophisticated, and their use in academic writing has become widespread – they are now part of our intellectual ecology. This makes meta-authorship – understood as a distinct form of epistemic agency in the production of academic papers – even more relevant today than it was ten years ago.

## 2. Prompt engineering and new forms of epistemic agency

Both the meta-authorship approach and the Senior Author Analogy share the assumption that the kind of expertise required for the production of AI-generated papers is not fundamentally different from the expertise involved in other forms of academic collaboration. In both cases, epistemic participation need not entail direct involvement in textual production, whether the relationship between the researcher and the AI system is understood as akin to doctoral supervision or to collaboration between a senior author and postdoctoral researchers. The difference, as we have seen, is that in the former case epistemic participation does not entail authorship – but rather meta-authorship – whereas in the latter it may warrant the attribution of authorship. There is now, however, a further reason to draw a distinction between meta-authorship and authorship proper. This follows not so much from recent technological developments per se, but from the gradual emergence of new societal practices in the domain of academic life.

The AI-mediated automation of academic writing now requires skills that depart from familiar forms of academic collaboration. This in turn compels us to revisit the assumptions underlying both the meta-authorship approach and the Senior Author Analogy. Even before the emergence of ChatGPT, it had already become clear that interaction with generative AI systems requires forms of epistemic competence that differ significantly from ordinary academic collaboration. In particular, the reliability and coherence of AI-generated outputs may vary considerably depending on prompt structure, parameter settings, and repeated interactions with the same system (Araujo, Almeida and Nunes, 2024). As a result, increasing attention has been given to the design of prompts capable of eliciting reliable and useful outputs from commercially available generative AI systems. The use of AI systems for academic writing therefore demands not merely thematic or methodological expertise, but also a new form of competence aimed at evaluating and calibrating the behaviour of such systems. This new kind of competence is now commonly discussed under the heading of “prompt engineering”.

While the prompt itself consists of textual information, the competence behind the creation of effective prompts is not identical with the competence involved in the work of doctoral supervisors and senior authors – it is a “new digital competence” (Korzynski *et al.*, 2023). Or, as another author puts it, “[p]rompt engineering emerges as an interdisciplinary field of study” (Bozkurt, 2024, p. 115; Cf. Henrickson and Meroño-Peñuela, 2025; Geroimenko, 2025; Warzel, 2023; Lee and Palmer, 2025). An effective prompt may require, for instance, an understanding of concepts such as zero-shot, few-shot, chain-of-thought, active prompting, retrieval-augmented prompting, structured prompting and task-specific prompting, even if these expressions themselves remain unfamiliar to the user (Sahoo *et al.*, 2024; Vatsal and Dubey, 2024). As researchers gradually acquire expertise in this new field of study, they will not be acting – and will certainly not be thinking – solely as doctoral supervisors and senior authors typically do. Their contribution to textual production will become increasingly procedural and artefact-oriented, rather than authorial. They will establish the epistemic constraints under which textual components will be generated and assembled, which is not the same as writing a text in the way authors typically do.

However, it does not follow from this that the asymmetry between the work of prompt engineers, on the one hand, and the work of doctoral supervisors and senior authors, on the other, affects the meta-authorship approach and the Senior Author Analogy in the same way. On the contrary, the emergence of prompt engineering as a new field of expertise suggests that the further automation of academic writing will increasingly resemble artefact design, system supervision, and the iterative adjustment of text-generation processes rather than authorship – or doctoral supervision – in the ordinary sense. Researchers will thus be acting as meta-authors or – as we might say now – prompt engineers, establishing and refining the conditions under which AI systems generate epistemically reliable outputs. However, the assumption that researchers have a legitimate claim to the authorship of the final textual product seems as misleading as the suggestion that engineers have a legitimate claim to the “authorship” of the final artefacts they help bring into existence. Not every form of highly creative endeavour need be framed in terms of authorship. We do not usually ask for the “authors” of artefacts such as turbines, bridges, or buildings. We speak here, rather, of inventors, designers, or creators. The production of academic literature may thus become increasingly detached from the act of writing itself. This may be especially apparent in the context of recursive meta-prompting, where even the generation of the prompts that guide textual production may be delegated to AI systems, as we shall see below.

Interestingly, the possibility of recognising contributions to academic publications without necessarily framing them in terms of authorship has recently been entertained by the proponents of the Senior Author Analogy themselves. In a subsequent paper, Hurshman and colleagues consider the possibility of introducing a “non-authorial status to the bylines of scholarly articles” (Hurshman *et al.*, 2026, p. 15). Under this proposal, LLMs could be listed as contributors rather than authors. Hurshman and colleagues, however, favour the attribution of authorship to LLMs, arguing that the adoption of the contributorship model would require substantial changes to existing practices of academic evaluation (Hurshman *et al.*, 2026, pp. 17–19). Although the alternative they consider concerns the epistemic status of AI systems rather than that of human researchers, it bears an important affinity to the meta-authorship approach: both envisage the recognition of significant intellectual contributions through a category other than authorship. Unlike the broader category of contributorship, however, meta-authorship is intended to identify a specific form of epistemic participation in textual production, rather than merely to provide a means of crediting non-authorial contributions.

The increasing use of the expression “meta-prompting” also provides an interesting illustration of the connection between prompt engineering and meta-authorship. A meta-prompt is not a prompt like any other; it operates at a higher level, specifying how prompts should be structured, generated, or refined. Yifan Zhang and colleagues define meta-prompting as “a framework that elevates the reasoning capabilities of large language models (LLMs) by focusing on the formal structure of a task rather than content-specific examples” (Zhang, Yuan and Yao, 2025). Geroimenko similarly describes meta-prompting as a technique involving “prompts about prompts” (Geroimenko, 2025, pp. 77–78). Zhang and colleagues further distinguish recursive meta-prompting, in which LLMs themselves generate and refine prompts. The emergence of the notion of meta-prompting does not by itself establish the validity of meta-authorship as a category. Nevertheless, it is striking that both concepts describe forms of higher-order epistemic activity. In neither case is the relevant agent primarily engaged in writing the final text. Rather, the agent establishes the conditions under which textual production occurs. The recent discussion of meta-prompting therefore provides an unexpected illustration of the kind of epistemic role that the concept of meta-authorship was originally intended to capture (Araujo, 2016b).

However, it might be argued now that the recent emergence of prompt engineering as a new field of study – or a new academic practice – does not seriously undermine the authorship claim at stake in the Senior Author Analogy. Indeed, even if prompt engineering compels us to rethink the epistemic role that researchers play in scientific publishing – shifting their activity from writing papers towards operating generative AI systems – why should that undermine authorship claims? Scientific knowledge is already distributed across different fields of expertise (Levy, 2025; Sloman and Fernbach, 2017). We should not therefore be surprised if prompt engineers are now recruited to work alongside other members of a research team. They might all, therefore, be regarded as having a legitimate claim to authorship of the resulting AI-generated paper. Even if this argument is accepted, however, it leaves a further question unanswered.

## 3. “Writing is part of the process of understanding”

Let us then assume that this is a plausible reply, and that the prompt engineer may claim authorship of a paper that an AI system generates under the epistemic constraints that he or she establishes. The assumption here seems to be that the authorship claim is justified because it is grounded in the epistemic control researchers retain over text generation, whether or not they actually write the paper. It is thus the prompt engineer who exercises epistemic control over the AI system, rather than the system exerting epistemic control over the engineer. But is this assumption plausible?

As researchers repeatedly interact with generative AI systems, they may become increasingly fluent in forms of human-machine communication that are effective for producing publishable academic output. It is therefore plausible that, over time, researchers may also adapt their research designs, methodological choices, and even the formulation of research questions to the “affordances” and “constraints” that underlie these systems (Maragno *et al.*, 2023; Norman, 2013). The assumption that it is the researcher who exercises epistemic control over the system, rather than the other way round, may thus become increasingly difficult to sustain. The idea that writing tools may shape our thought has, indeed, a long intellectual history. As early as 1882, Nietzsche observed in a letter to Heinrich Köselitz that “our writing equipment works along with our thoughts” (“unser Schreibzeug arbeitet mit an unseren Gedanken”) (Nietzsche, 2002, p. 18), suggesting that new writing tools may participate in the formation of thought rather than merely help us record it. Later reflections on textual production extended this intuition beyond the individual writer. Thomas Frick, drawing on Ong, Yates, McLuhan, and Eisenstein, argued that “our mentalities have mutated remarkably through our involvement with, first, writing, and then the technology of printing” (Frick, 1985, p. 126). But does it follow from this that such transformations enhanced our capacity for understanding? Possibly. Yet it is also conceivable that some contemporary forms of AI-mediated textual production may dramatically improve efficiency while diminishing other intellectual capacities that academic writing has traditionally helped cultivate.

Prompt engineering may not only compel us to rethink the epistemic role of researchers in scientific publishing, but also transform the ways in which researchers formulate problems, structure arguments, and conceptualise research tasks. Because prompt engineering is only gradually emerging as a widespread new form of academic competence, we cannot yet anticipate the extent of the “cognitive restructuring” (Panda, 2026, p. 4199) it is likely to cause, or assess the societal implications of that restructuring. As Swaroop Panda observes, “millions of people have quietly learned to think in prompts” and thereby acquired “a new dialect, a specialized grammar of request making” (Panda, 2026, p. 4199). The issue at stake here is not merely the emergence of a new academic competence in the production of research papers, but the possibility that interaction with generative AI systems may gradually reshape the cognitive practices underlying scientific research itself. In this sense, prompt engineering may indeed constitute, as Charlie Warzel suggests, “an emergent form of thinking” (Warzel, 2023). As a result, just as younger generations of researchers may never have used a typewriter, they may now increasingly come to regard AI-mediated textual production as a normal component of academic life, thereby assuming uncritically that authorship need not involve direct participation in writing. Societal practices do indeed change, and there is no reason to decide beforehand how the concept of authorship should be used in the future. Yet the question at stake here extends beyond authorship and has broader intellectual implications.

Let us then further admit, for the sake of argument, that the authorship claim might still seem plausible in the light of this new academic setting, in which the traditional intellectual effort involved in writing gradually gives way to the design, calibration, and management of generative systems. Now, even if prompt engineers could plausibly claim authorship of AI-generated papers, we would still have to face another question: does the AI-mediated automation of textual production affect the kind of understanding traditionally associated with academic writing itself? Human knowledge is undoubtedly distributed across different fields of expertise. Yet the extent to which this understanding of the distribution of epistemic expertise adequately captures intellectual practices across different disciplines is less clear. Philosophical thinking, in particular, may involve forms of understanding that are not easily separable from the activity of writing itself. This possibility was articulated by Hannah Arendt in a 1964 interview, when she remarked: “I must understand. This understanding for me also entails writing. Writing is part of the process of understanding” (Arendt, 1994, p. 3). Her point is not merely that writing communicates thought, but that thought itself may partly emerge through the act of writing. If this is correct, then the increasing automation of textual production may gradually transform not only how research papers are produced, but also the cognitive practices through which understanding has traditionally been achieved – especially in the humanities.

A similar intuition can be discerned in Wittgenstein’s remarks on the relationship between thinking and its linguistic expression. In the *Blue Book*, Wittgenstein explicitly refers to the activity of thinking “by writing” (Wittgenstein, 2007 [1958], p. 6), while in *Philosophical Grammar* he draws attention to the expression “I think with my pen” (Wittgenstein, 1980 [1969], p. 106). Although Wittgenstein’s philosophical concerns differ from Arendt’s, both invite us to reconsider the assumption that writing merely provides a linguistic expression for independently constituted thoughts. If writing is, in some contexts, partly constitutive of thinking, then the delegation of textual production to AI systems may also entail the delegation of some of the intellectual activities through which understanding is achieved.

Niklas Luhmann similarly emphasised the constitutive role of writing in thinking: “[W]ithout writing one cannot think” (“Ohne zu schreiben, kann man nicht denken”), at least not in a sophisticated manner that allows further intellectual connections to be established (Luhmann, 1981, p. 222). What is particularly interesting about Luhmann in the present context, however, is that he explicitly connected the activity of thinking through writing with the use of a non-human communication partner. Long before the emergence of contemporary generative AI systems, Luhmann relied on sustained interaction with his slip box (*Zettelkasten*), which he described as a “thinking and writing machine” (“Denk- und Schreibmaschine”) (quoted in Haarkötter, 2021, p. 399) or a “communication partner” (*Kommunikationspartner*) (Luhmann, 1981).

By the end of his life, Luhmann’s *Zettelkasten* comprised approximately 90,000 handwritten cards (Schmidt, 2018, p. 54). The extent of his academic productivity is equally remarkable: he published more than 500 titles during his lifetime (Schmidt, 2018, p. 54), and his literary estate contains more than 150 unpublished manuscripts (Schmidt, 2013, p. 176). Asked about his unusually high academic output, Luhmann argued that he could not have done all the work alone, and that he had to rely on interaction with his *Zettelkasten* to come up with new ideas and systematise his thinking. Luhmann went so far as to compare his own intellectual activity, mediated by his *Zettelkasten*, to that of a computer:

> “My *Zettelkasten* technique, however, goes a long way towards answering your question about the extent of my publication activity. After all, I do not do all the thinking on my own. Much of it takes place in the *Zettelkasten* itself. […] New ideas then emerge from the various ways in which the slips of paper relating to individual concepts can be combined. Without the slips, that is, by thinking alone, I would never have arrived at such ideas. My head is, of course, indispensable for jotting down these ideas, but it cannot be held solely responsible for them. In this respect, I work like a computer, which can also be creative in the sense that, by combining the data fed into it, it produces new results that could not have been foreseen in that form”. (Luhmann, 1987, pp. 142, 144–145, my translation).

In contemporary terms, one might therefore describe Luhmann’s *Zettelkasten* as a machine for controlled serendipity (cf. Schmidt, 2018). Luhmann was not alone in acknowledging the creative role of a card index in intellectual production. Roland Barthes similarly made public the role of his own extensive card index (comprising 12,250 note cards by the time of his death) in the production of his writings, prompting Peter Krapp to describe it as a “co-author of his texts” (Krapp, 2006, p. 363). For Barthes, making this practice public was itself a way of challenging what he regarded as the “old myth” that language is a mere instrument for the expression of thought and, consequently, that writing is a “simple instrumental practice” (Barthes, 1985, p. 177). But if the use of a non-digital information-processing system can enhance a researcher’s capacity for autonomous thinking, why should the same not be true of a considerably more sophisticated digital system? What, if anything, distinguishes the epistemic role played by Luhmann’s *Zettelkasten* from that played by a generative AI system in contemporary academic writing?

There is indeed an important difference between Luhmann’s interaction with his “thinking and writing machine” and some of the ways in which researchers currently interact with generative AI systems. The notes Luhmann wrote were not prompts intended to elicit the production of texts by a machine. Rather, the very activity of writing the notes, articulating ideas and establishing connections between them was an integral part of his thinking. Once incorporated into the *Zettelkasten*, these notes could enter into new and often unexpected conceptual relationships, giving rise to insights that Luhmann had not anticipated when he originally wrote them. The *Zettelkasten* thus functioned as a machine for controlled serendipity (Schmidt, 2013, pp. 168, 175, 2018, pp. 54–55, 59). What makes Luhmann’s example particularly instructive is that his reliance on a non-human partner enhanced, rather than dispensed with, the practice of thinking through writing. The relevant distinction, therefore, is not between technologically mediated and technologically unmediated thinking, but between different forms of technological mediation and the intellectual activities they enable us to exercise or allow us to delegate.

One might object that Arendt, Wittgenstein, Luhmann, and Barthes were working within the humanities and social sciences and that their observations concerning the constitutive role of writing in thinking may have limited relevance to other fields of research, particularly the natural and experimental sciences. Yet similar questions have recently emerged in scientific publishing and AI research itself. A 2025 editorial in *Nature Reviews Bioengineering* – entitled “Writing is thinking” – argued that scientific writing is not merely a vehicle for communicating results but also a means of generating and organising thought (*Nature Reviews Bioengineering*, 2025). More recently, Horvitz and West warned in *Science* that human understanding of increasingly sophisticated AI systems may be declining even as those systems become more deeply integrated into human activities (Horvitz and West, 2026). Although these discussions arise in different disciplinary contexts, they converge on a common concern: the possibility that growing reliance on AI systems may affect not only how knowledge is produced and communicated, but also the forms of human understanding upon which meaningful knowledge production depends.

This concern becomes particularly relevant in the current highly competitive academic environment, increasingly driven by rankings, citation counts, impact factors, grant metrics, and other indicators of academic success. AI systems can potentially boost academic performance as measured by these indicators. It remains unclear, however, whether the increasing replacement of autonomous human writing by prompt engineering will preserve the forms of systematic reflection and conceptual thinking that have traditionally been associated with scholarly writing. Recent experimental research in the domain of mathematics education suggests that improvements in task performance resulting from AI assistance need not translate into improvements in the competences required to perform the same tasks independently (Bastani *et al.*, 2025). Whether similar effects occur in the domain of academic writing remains an important question for further empirical research.

Even if the production of AI-generated academic texts can be reconciled with existing standards of good academic practice, provided that relevant criteria of transparency and accountability are met, the ethical implications of AI-mediated textual production extend beyond the attribution of authorship. As we have seen, they also concern the intellectual capacities that researchers exercise and cultivate in the course of their academic activities. Yet the problem is not confined to individual researchers or even to successive generations of researchers. The widespread use of generative AI systems may also transform the epistemic environment in which scientific research is conducted. Two emerging phenomena illustrate this further dimension of the problem: data leakage and LLM collapse.

# 4. Beyond authorship: Data leakage and LLM collapse

## *4.1. Data leakage and involuntary co-authorship*

Let us return to the Senior Author Analogy and the meta-authorship approach, which is based on the analogy with doctoral supervision. Both analogies invite us to consider a further asymmetry between human researchers and AI systems. Postdoctoral researchers and doctoral students can only work on a limited number of projects with their respective senior authors and supervisors at a time. Early-career researchers learn a great deal from interaction with experienced researchers. Understandably, postdoctoral researchers and doctoral students are not expected to pass on sensitive information regarding such interactions to other research teams or doctoral students working on similar projects. That would compromise the originality of their own research and their ability to compete for funds and recognition in the scientific community. By “sensitive information” I mean, for instance, details about methods, working hypotheses, hard-to-track bibliographic references, and empirical data. Now, think of doctoral students and postdoctoral researchers as proxies for AI systems, and of supervisors and senior authors as proxies for researchers at different stages of their academic careers. That is, indeed, the point of both the meta-authorship approach and the Senior Author Analogy (Fig. 1).

Although human researchers can only work on a limited number of projects, the same AI-based service can be used by vast numbers of researchers simultaneously. Both the meta-authorship discussion from 2016 and the more recent Senior Author Analogy from 2025 tend to treat the interaction between a researcher and an AI system in isolation, as though the AI system used by one researcher operated independently of the AI system used by another. Yet researchers increasingly rely on widely shared AI-based services such as ChatGPT, Claude, Perplexity AI, Consensus, Elicit, NotebookLM, and SciSpace (Heidt, 2025). Depending on the policies and technical architecture of the AI system in question, information provided by one researcher during interaction with the system may subsequently be incorporated into datasets used to improve its performance. The knowledge and expertise contributed by one researcher may thus find their way into AI-generated outputs delivered to other researchers. Insofar as these outputs are subsequently incorporated into scholarly publications, the researcher who originally provided the information may become, in an important sense, an involuntary and uncredited “meta-author” or “co-author” of papers published by other researchers. At the outset of this chapter, I had suggested that meta-authorship might become a legitimate practice on the assumption that the AI system itself would not plagiarise. Yet, given the possibility of data leakage, this may not prove a plausible assumption, whether or not the system’s behaviour can appropriately be described using the verb “plagiarise”.

A researcher may thus appropriate another researcher’s ideas without intending to do so. Data leakage has emerged as an ethical issue in the context of finance, healthcare, industry, software engineering, and business (Mektrakarn, 2026; PortSwigger, 2026; Bobm, 2025; Samanta, 2025). The implications of data leakage for authorship and the attribution of intellectual credit in scientific publications, however, have received comparatively little attention. If we take seriously the forms of epistemic participation identified by the Senior Author Analogy and the meta-authorship approach, then we may have to admit that AI systems designed to assist in the generation of scholarly papers may end up creating vast networks of involuntary – and uncredited – forms of co-authorship across the scientific community. Because scientific knowledge, as we have seen, is distributed across different academic settings, it should come as no surprise if such networks emerge. Still, it might turn out to be frustrating to discover that one’s otherwise original idea made its way into another publication because of the feedback provided by the system to another researcher working along the same thematic and methodological lines.

While data leakage raises questions concerning the provenance and attribution of intellectual contributions, the increasing circulation of AI-generated academic texts raises a further problem. What happens when the outputs of generative AI systems themselves become a significant part of the epistemic environment from which subsequent outputs are generated? The concern here is no longer merely that researchers might inadvertently appropriate the ideas of other researchers, but that the conditions under which genuinely new knowledge is produced might themselves be compromised.

## *4.2. LLM collapse and epistemic diversity*

As an increasing number of AI-generated texts are published and made available online, there is a growing possibility that such texts will be incorporated into the datasets used to train AI systems. This, in turn, may compromise the capacity of AI systems to promote the advancement of knowledge, insofar as their outputs become increasingly dependent on previous AI-generated outputs rather than on independent, non-AI-driven research (Araujo, Almeida and Nunes, 2024). The progressive degradation of models resulting from recursive training on model-generated data has been called “model collapse” or, in the specific context of large language models, “LLM collapse” (Gambetta *et al.*, 2025;

Shumailov *et al.*, 2024). Model collapse is not, however, an inevitable consequence of the inclusion of AI-generated material in training datasets; much depends on how such material is selected and combined with independently generated data (Gerstgrasser *et al.*, 2024). In philosophical terms, LLM collapse reminds us of a paradoxical situation described by Ludwig Wittgenstein in *Philosophical Investigations* in which one tries to verify the accuracy of the information in a newspaper by reading a second copy of the very same newspaper: “§258. [...] I have no criteria of correctness.” “§265. [...] As if someone were to buy several copies of today’s morning paper to assure himself that what it said was true” (Wittgenstein, 2009). Thus, although AI systems can play a major role in scientific research, their widespread use can also compromise the kind of epistemic diversity that underlies the production of innovative knowledge. An experimental study in the domain of fictional writing has shown that access to AI-generated ideas can enhance individual creativity while simultaneously reducing the collective diversity of the texts produced (Doshi and Hauser, 2024). This raises the question of whether similar effects might occur in the domain of academic writing, even in the absence of LLM collapse.

## 5. Conclusion

When I introduced the concept of meta-authorship in 2016, the possibility that researchers might generate publishable academic texts without directly engaging in their writing was still largely a matter of speculation. Ten years later, the question is no longer merely whether such practices can be reconciled with established standards of academic integrity. The emergence of prompt engineering as a new form of academic competence compels us to reconsider the nature of the epistemic participation involved in the production of academic texts. Yet even if we grant that researchers may legitimately claim authorship of AI-generated papers, questions remain concerning the intellectual capacities that researchers exercise, cultivate, and transmit to subsequent generations. The acquisition of new forms of epistemic competence does not necessarily compensate for the loss, or the non-acquisition, of other forms of competence.

Further research on the ethics of AI-generated academic texts will therefore have to address not only the changing cognitive practices of individual researchers, but also the transformation of the wider epistemic environment in which scientific research is conducted. The phenomena discussed here under the headings of data leakage and LLM collapse illustrate some of the challenges that are only beginning to emerge. To what extent might AI-mediated research give rise to networks of involuntary and uncredited intellectual collaboration? How can the epistemic diversity upon which the advancement of knowledge depends be preserved in an academic environment increasingly populated by AI-generated texts? And how can we assess the intellectual capacities of successive generations of researchers if conventional indicators of academic performance increasingly reflect the capabilities of the AI systems upon which they rely?

Nearly six decades ago, Roland Barthes famously proclaimed the “death of the author”, suggesting that our understanding of literature was “tyrannically centred on the author” (Barthes, 1977 [1967], p. 143; cf. Araujo, 2016a). It is particularly instructive, in the present context, that Barthes himself also sought to demystify the figure of the author by drawing attention to the material practices through which his own texts came into existence. The increasing automation of textual production may now invite us to revisit the “death of the author” debate in a different context and for different reasons. Without denying the importance of questions concerning authorship, originality and the attribution of intellectual credit, we may need to devote increasing attention to other forms of epistemic participation. What is ultimately at stake is not merely who can legitimately claim authorship of an academic text, but how human beings will continue to participate in the practices through which knowledge and understanding are produced, critically examined and transmitted across generations.

## 6. Acknowledgements

Research for this chapter was carried out in connection with projects that, at different stages, received generous funding from FAPERJ (Carlos Chagas Filho Foundation for Research Support of the State of Rio de Janeiro, Brazil), CNPq (National Council for Scientific and Technological Development, Brazil), and the Alexander von Humboldt Foundation (Germany). I would also like to express my gratitude to Guilherme de Almeida and José Luiz Nunes for their critical comments and suggestions on a previous draft of this chapter. An earlier version of the chapter was presented at the “IV Seminario Iberoamericano de Ética Tecnológica (4SIETEC)” in Granada, Spain, on 11 June 2026. I am deeply grateful both for the feedback I received during the discussion and for the financial support provided by the Spanish Agencia Estatal de Investigación for our research project AUTAI (Inteligencia Artificial y Autonomía Humana, PID2022-137953OB-I00). In particular, I would like to thank my colleagues Francisco Lara, Pedro Francés-Gómez, Blanca Rodríguez López, and Joan Llorca Albareda for organising this event.

## 7. Declaration of generative AI use

In preparing and revising this manuscript, I used ChatGPT (OpenAI) as an interlocutor in an iterative process of intellectual discussion, bibliographical exploration, critical examination of arguments, and textual revision. The system also assisted in the preparation of Fig. 1. I have reviewed the final version of the manuscript and take full responsibility for its contents, including its arguments, factual claims and bibliographical references.